\documentclass[twocolumn,aps,prl,reprint,showpacs,raggedbottom,nobalancelastpage,amssymb,superscriptaddress,longbibliography]{revtex4-2}
\usepackage[utf8]{inputenc}
\pdfoutput=1
\usepackage{color}
\usepackage{graphicx}
\usepackage{physics}
\usepackage{braket}
\usepackage{mathtools}
\usepackage[utf8]{inputenc}
\usepackage{siunitx}
\usepackage{lipsum}
\usepackage{CJKutf8}
\usepackage[hypertexnames=false]{hyperref}

\def\Tr{\mathrm{Tr}}

\def\Norb{N_\mathrm{orb}}

\usepackage{tikz}

\begin{document}
\title{Deconfined quantum critical points on the fuzzy sphere: absence of symmetric fixed points in the SO(5)~nonlinear sigma model with Wess--Zumino--Witten term}

\author{Lidia~Stocker}
\email{stocker@pks.mpg.de}
\affiliation{Max Planck Institute for the Physics of Complex Systems, N\"othnitzer Strasse 38, 01187 Dresden, Germany}

\author{Emilie~Huffman}
\email{ehuffman@wfu.edu}
\affiliation{Department of Physics and Center for Functional Materials, Wake Forest University, Winston-Salem, North Carolina 27109, USA}

\author{Johannes~S.~Hofmann}
\email{jhofmann@pks.mpg.de}
\affiliation{Max Planck Institute for the Physics of Complex Systems, N\"othnitzer Strasse 38, 01187 Dresden, Germany}

\begin{abstract}
Deconfined quantum criticality describes continuous quantum phase transitions between states that spontaneously break different symmetries and are therefore incompatible with the conventional Landau paradigm. Its archetypal realization is the N\'eel antiferromagnet to valence bond solid (VBS) transition, whose putative continuity remains unresolved despite compelling signatures of approximate scale invariance and an emergent $\mathrm{SO}(5)$ symmetry unifying the N\'eel and VBS order parameters. Among the leading field-theory candidates for the N\'eel--VBS transition is the nonlinear sigma model with a Wess--Zumino--Witten term. Here, we study its $ \mathrm{SO}(5) \cong \mathrm{Sp}(2)/\mathbb{Z}_2$ 
realization, relevant to the N\'eel--VBS transition, together with its extension to a family of $\mathrm{Sp}(N)$ models. Using a fuzzy-sphere regularization and hybrid Monte Carlo, we access large system sizes up to $\Norb = 193$. From a finite-size renormalization group (RG) construction, we calculate the beta function and find no symmetric real fixed point for $\mathrm{Sp}(2)$, but instead an extended regime of slow flow for the couplings and system sizes studied. In contrast, higher-$\mathrm{Sp}(N)$ models exhibit a pair of real fixed points whose evolution with $N$ is consistent with 
a fixed-point collision between $N=2$ and $N=4$. 
This suggests a pair of complex fixed points controls the RG flow of the $\mathrm{SO}(5)$-symmetric model, explaining the apparent scale invariance and emergent $\mathrm{SO}(5)$ symmetry observed in the Néel–VBS transition.
\end{abstract}

\maketitle


\paragraph*{Introduction.} Quantum phase transitions beyond the Landau paradigm form a major open area of inquiry in condensed matter physics~\cite{senthilDeconfinedQuantumCritical2004,senthilDeconfinedQuantumCritical2023}. The archetypal example is the transition between an antiferromagnetic N\'eel state, which spontaneously breaks $\mathrm{SO}(3)$ spin-rotation symmetry, and a valence-bond-solid (VBS) state, which preserves spin symmetry but breaks lattice rotations through a spatial pattern of singlet bonds~\cite{readValencebondSpinPeierlsGround1989,readSpinPeierlsValencebondSolid1990,murthyActionHedgehogInstantons1990,motrunichEmergentPhotonsTransitions2004}. Since the two phases break symmetries belonging to groups where neither is the subgroup of the other, Landau theory predicts either a first-order transition or an intermediate coexistence phase. Deconfined quantum criticality, instead, conjectures a direct continuous transition with fractionalized degrees of freedom coupled to an emergent gauge field~\cite{Senthil2003Quantum,senthilDeconfinedQuantumCritical2004,wangDeconfinedQuantumCritical2017,senthilDeconfinedQuantumCritical2023,Cui2025Deconfined}. For the N\'eel--VBS transition, one compelling possibility is an emergent $ \mathrm{SO}(5)$ symmetry that rotates the order parameters of these two phases into one another~\cite{PhysRevLett.115.267203,wangDeconfinedQuantumCritical2017,senthilDeconfinedQuantumCritical2023}.

Numerically, these putative continuous transitions exhibit a remarkably robust pattern across otherwise rather different microscopic realizations. Evidence for an emergent $\mathrm{SO}(5)$ symmetry unifying 
the N\'eel and 
VBS order parameters has been observed in classical loop and dimer ensembles, sign-problem-free quantum-spin models, and interacting-fermion models~\cite{nahumDeconfinedQuantumCriticality2015,PhysRevLett.122.080601,li2019deconfinedquantumcriticalityemergent}. A notable fermionic example is the confinement transition of a lattice $\mathbb{Z}_2$ gauge theory coupled to fermions, described by $\mathrm{SU}(2)$ QCD$_3$ with an additional adjoint Higgs field~\cite{Gazit_2018}. An analogous unification of the three quantum-spin-Hall and two $s$-wave-pairing components has been observed at fermionic quantum-spin-Hall--superconductor transitions~\cite{PhysRevB.108.L121111}. The evidence includes approximately rotationally invariant joint order-parameter distributions, matching scaling dimensions or susceptibility ratios, and, in fermionic models, a low-energy generator that rotates between the two orders. These observations do not by themselves determine the order of the transition: the approximately $\mathrm{SO}(5)$-symmetric regime may be governed by a genuine critical point or by a slow RG flow preceding an ultimately first-order transition. In $J$-$Q$ spin models~\cite{Sandvik2006Evidence}, persistent scaling violations have been attributed to a weak first-order transition~\cite{kuklovDeconfinedCriticalityGeneric2008,demidioDiagnosingWeaklyFirstorder2023} or to two divergent length scales~\cite{shaoQuantumCriticalityTwo2016}, while recent large-scale simulations point to proximity to an $\mathrm{SO}(5)$ multicritical point~\cite{takahashiSO5MulticriticalityTwodimensional2026} and some fermionic realizations remain compatible with a continuous phase transition~\cite{Liu_2019}. Resolving this question requires going beyond finite-size signatures of scale invariance and directly probing the long-distance behavior of the critical field theory.

The leading field-theory candidate for the N\'eel--VBS transition is the $\mathrm{SO}(5)$ nonlinear sigma model (NLSM) with a level-one 
Wess--Zumino--Witten (WZW) term~\cite{tanakaManyBodySpinBerry2005,senthilCompetingOrdersNonlinear2006,leeWessZuminoWittenTermsGraphene2015,wangDeconfinedQuantumCritical2017,Zou_2021}. The five-component unit vector $\boldsymbol{n} = (\boldsymbol{N},\boldsymbol{V})\in S^4$ combines the three N\'eel and two VBS order-parameter components such that its fluctuations are governed by the Euclidean action
\begin{equation}
S[\boldsymbol{n}] = \int d^3x \left[
\frac{(\partial_\mu\boldsymbol{n})^2}{2g}
+ \lambda\,\mathcal{A}(\boldsymbol{n})
\right]
+ 2\pi i\,\Gamma_{\mathrm{WZW}}[\boldsymbol{n}],
\label{eq: NLSM WZW}
\end{equation}
where $\mu=0,1,2$ are the Euclidean spacetime coordinates,  $g$ controls the strength of fluctuations, the anisotropy, $\mathcal{A}=2 \boldsymbol{N}^2 - 3 \boldsymbol{V}^2$, breaks $\mathrm{SO}(5)$ symmetry and tunes between the N\'eel and VBS sectors while preserving independent rotations within them, and $\Gamma_{\mathrm{WZW}}$ is the topological WZW term at level one. 
The WZW term is required by the nontrivial quantum numbers of topological defects: a vortex in the VBS order carries spin~$1/2$, and a hedgehog in the N\'eel order carries VBS charge~\cite{haldaneFractionalQuantizationHall1983,levinDeconfinedQuantumCriticality2004,wangDeconfinedQuantumCritical2017,Zou_2021}. 

\begin{figure}
\centering\includegraphics[width=8.6cm]{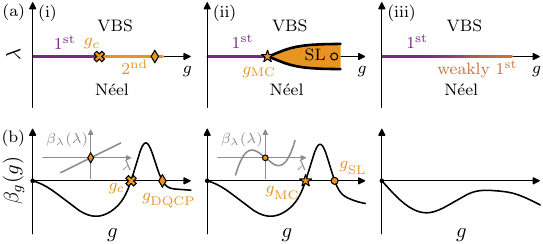}
	\caption{\textit{Possible critical behavior of the N\'eel--VBS transition.} (a) Schematic phase diagrams with $g$ and $\lambda$ indicating the local symmetry-preserving and anisotropy directions, cf. Eq.~\eqref{eq: NLSM WZW}.
(b) Schematic profiles of $\beta_g(g)$.
The columns illustrate (i) a continuous-transition regime adjoining a first-order regime, (ii) a multicritical point adjoining an intermediate SL phase, and (iii) a weakly first-order transition with slow flow. Insets in  (b,i) and (b,ii) distinguish between the DQCP and multicritical scenarios in the beta function $\beta_\lambda(\lambda) = d\lambda/d\ln{\ell}$ around $g_\mathrm{DQCP}$ and $g_\mathrm{SL}$, respectively. The cross and star mark where the first-order line ends in (i) $g_c$ and (ii) $g_{\mathrm MC}$. The diamond marks the $g_\mathrm{DQCP}$ fixed point that controls the second-order line. The circle marks the stable $g_\mathrm{SL}$ fixed point. The small black circles mark the trivial fixed point. The orange lines, regions, and points are $\mathrm{SO}(5)$-symmetric.}
	\label{fig: figure 1}
\end{figure}

Whether this theory has a genuine deconfined quantum critical point (DQCP) depends on the structure of its infrared RG flow in the plane of the coupling $g$ and the anisotropic coupling $\lambda$. In Fig.~\ref{fig: figure 1}(a), we sketch three possibilities. In scenario~(i), the $\mathrm{SO}(5)$-symmetric $\lambda=0$ line has a critical point $g_c$. For $g<g_c$, tuning $\lambda$ through zero drives a first-order transition between the N\'eel and VBS phases, while for $g>g_c$ tuning $\lambda$ through zero drives a continuous transition (DQCP)~\cite{senthilDeconfinedQuantumCritical2004}. In scenario~(ii), a direct continuous transition between the VBS and N\'eel phases occurs only at a multicritical point $g_{\mathrm MC}$, which requires tuning both $g$ and $\lambda$. For $g> g_{\mathrm MC}$, the N\'eel and VBS phases are separated by a spin-liquid (SL) phase~\cite{chenEmergentConformalSymmetry2024,chenPhases$2+1mathrmD$SO52024,daliaoNumericalEvidenceCritical2026,liDecodingSO5Deconfined2026a}. In scenario~(iii), no symmetric critical point exists, and the transition between VBS and N\'eel is first order for all $g$. Over a broad range of couplings, however, the RG flow is slow and the transition is only weakly first order. This slow flow results in apparent scale invariance on finite systems, but large enough systems ultimately reveal a first-order transition~\cite{wangDeconfinedQuantumCritical2017,nahumNoteWessZuminoWittenModels2020,maTheoryDeconfinedPseudocriticality2020,yangConformalOperatorFlows2026a}.  

In this work, we address the central question of whether the continuum theory of Eq.~\eqref{eq: NLSM WZW} describing the N\'eel--VBS transition flows to a DQCP, a multicritical point, or whether 
the apparent scale invariance reflects slow flow without true criticality. To this end, we study a fuzzy-sphere regularization~\cite{zhuUncoveringConformalSymmetry2023} of the $\mathrm{SO}(5)$ NLSM--WZW theory and its extension to a family of $\mathrm{Sp}(N)$ models~\cite{huffmanGeneralizingDeconfinedCriticality2026} using hybrid Monte Carlo (HMC) with global auxiliary-field updates to access large system sizes. We extract the infrared flow by adapting Hasenbusch's finite-size RG approach to calculate the beta function~\cite{hasenbuschCubicFixedPoint2023,hasenbusch$ensuremathphi^4$LatticeModel2024}. For $\mathrm{Sp}(2)$, the case relevant to the N\'eel--VBS transition, we find no symmetric real fixed point but an extended regime of slow flow. By comparing with $N\geq4$, where a stable and an unstable $\mathrm{Sp}(N)$-symmetric fixed point pair exist and approach each other as $N$ decreases, we attribute this slow flow to fixed-point annihilation between $N=4$ and $N=2$.

\paragraph*{Model and method.} To investigate the infrared behavior of Eq.~\eqref{eq: NLSM WZW}, we study a fuzzy-sphere regularization of the symmetry-preserving theory. The construction extends to a family of Grassmannian nonlinear sigma models with target space $\mathrm{Sp}(N)/[\mathrm{Sp}(N/2)\times\mathrm{Sp}(N/2)]$ and a level-one WZW term, with $N=2$ corresponding to the $\mathrm{SO}(5)$ theory introduced above~\cite{huffmanGeneralizingDeconfinedCriticality2026,Zhou:2024zud}. Rather than discretizing space on a lattice, it projects $2N$ flavors of interacting fermions onto the lowest Landau level (LLL) of a sphere threaded by a magnetic monopole flux $4\pi s$~\cite{ippolitiHalffilledLandauLevels2018,wangPhases212021,zhuUncoveringConformalSymmetry2023,heFuzzySphereJourney2026}. The projection results in a Hamiltonian that preserves the symmetries of the continuum theory. We begin by introducing the notation used throughout this work and presenting the resulting Hamiltonian, with technical details summarized in the Supplemental Material~\cite{supmat}.

The LLL Hilbert space consists of $\Norb=2s+1$ orbitals per fermion flavor. The sphere radius, in units of the magnetic length $l_B$, is given by $R/l_B=\sqrt{\Norb}$, which keeps the Landau-level density fixed in the thermodynamic limit. After projecting the interactions onto the LLL, the Hamiltonian is
\begin{equation}
H=\frac{4\pi}{R^2}
\left[
U\sum_{lm}n^\dagger_{lm}n^{\phantom\dagger}_{lm}
-\frac{V}{N}\sum_m\Delta^\dagger_{2s,m}\Delta_{2s,m}^{\phantom\dagger}
\right]. \label{eq: Hamiltonian}
\end{equation}
Here, $n_{lm}$ denotes the angular-momentum components of the density with $0\le l\le 2s$, $\Delta_{2s,m}$ denotes the pairing field in the fixed $l=2s$ sector, and $m$ labels the corresponding $z$-component of angular momentum. The coupling $U>0$ penalizes local density fluctuations, while $V>0$ favors correlations in the $l = 2s$ pairing channel. Unless stated otherwise, we parameterize the couplings as $U=\cos\theta$ and $V/N=\sin\theta$, with $\theta\in(0,\pi/2)$. In this way, $\theta$ spans the full range of $V/U\geq 0$ while keeping the overall interaction strength fixed.

The microscopic Hamiltonian preserves SO(3) rotational symmetry in space, global $\mathrm{Sp}(N)$ flavor symmetry, $U(1)$ charge conservation, and an antiunitary particle-hole symmetry at half filling. Its long-wavelength description has the same internal $\mathrm{Sp}(N)$ symmetry and anomaly as the Grassmannian NLSM with a level-one WZW term~\cite{huffmanGeneralizingDeconfinedCriticality2026}. 

\begin{figure*}
\centering\includegraphics[width=0.9\textwidth]{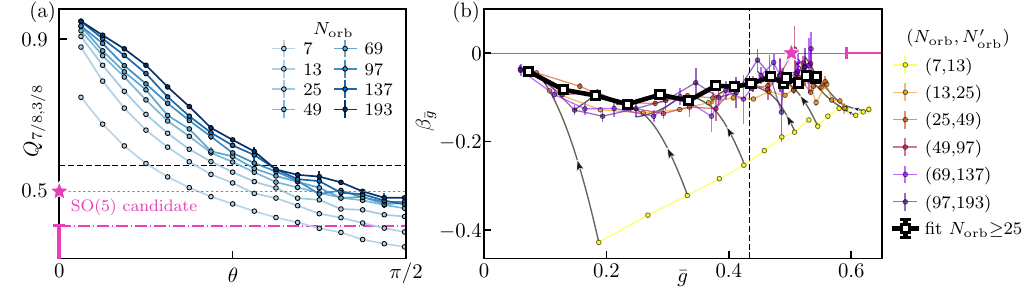}
	\caption{\textit{Critical behavior of $Sp(2)$}. (a) Dimensionless correlator, cf. Eq.~\eqref{eq: dimensionless ratio coupling}, for $U = \cos{\theta}$, $V/N = \sin{\theta}$.
    (b) Corresponding finite-difference beta function, cf. Eq.~\eqref{eq: beta finite difference}, and fitted beta function, cf. Eq.~\eqref{eq: beta function fitted}, for $\bar{g}\equiv 1-Q_{7/8,3/8}$ and system sizes $\left\{25,\ldots,193\right\}$. 
    Black dashed lines indicate the unitarity bound and pink dotted (dashed) lines in (a) and star (solid line) in (b) indicate the bootstrap results for a CFT with one (without) a relevant $\mathrm{SO}(5)$ singlet, see End Matter.
    }
	\label{fig: figure 2}
\end{figure*}

The particle-hole symmetry ensures a non-negative fermion weight, making the numerical simulations sign-problem-free for auxiliary-field quantum Monte Carlo~\cite{troyerComputationalComplexityFundamental2005,wuSufficientConditionAbsence2005,hofmannQuantumMonteCarlo2024,huffmanGeneralizingDeconfinedCriticality2026}. To study the resulting strongly-coupled Hamiltonian, we employ the HMC algorithm~\cite{scalettarHybridMoleculardynamicsAlgorithm1987,duaneHybridMonteCarlo1987, beylRevisitingHybridQuantum2018}. Conventional auxiliary-field quantum Monte Carlo updates the auxiliary fields locally in imaginary time. HMC instead evolves the entire auxiliary-field configuration through molecular-dynamics trajectories and accepts or rejects it in a single global Metropolis step. Together with several algorithmic optimizations~\cite{luntsNonHertzMillisScalingAntiferromagnetic2023} described in the Supplemental Material~\cite{supmat}, this enables simulations of large systems up to $N_{\rm orb}=193$.

\paragraph*{RG framework.} The natural framework for resolving the scenarios of Fig.~\ref{fig: figure 1}(a) is the renormalization group (RG) flow, which describes how the effective theory evolves from short to long distances. Within the $\mathrm{Sp}(N)$-symmetric parameter space $\lambda=0$,
this evolution is captured by the running coupling $g(\ell)$, where $\ell$ denotes the length scale at which the system is probed, and its beta function~\cite{Cardy_1996}
\begin{equation}
\beta_g(g) = \frac{d g}{d\ln\ell} 
.
\label{eq: beta function definition}
\end{equation}
Zeros $\beta_g(g^*) = 0$
correspond to fixed points of the flow. A zero with negative slope, 
$\beta_g'(g^\ast)<0$, is infrared-stable: nearby trajectories are attracted toward $g^\ast$ as $\ell$ increases. A zero with positive slope is infrared-unstable.

As a parameter of a theory is varied (here the fermionic flavor number $N$), two fixed points of the theory can approach each other and merge. At the critical value $N_c$, the maximum of the beta function touches zero. For $N < N_c$, no real fixed points remain: 
the two fixed points continue as a complex-conjugate pair in the 
complexified coupling space~\cite{kaplanConformalityLost2009,herbutChiralSymmetryBreaking2016}. The beta function no longer crosses zero but may get very close to zero near its extremum. In this parameter regime, the flow never stops but may be very slow over the coupling range in the vicinity of the extremum, producing an extended regime of apparent scale invariance 
without true criticality. 

The three scenarios of Fig.~\ref{fig: figure 1}(a) result in distinct profiles of the beta function along the $\lambda = 0$ symmetry line,
see Fig.~\ref{fig: figure 1}(b). In scenario (i), the beta function has an unstable zero at $g_c$, separating the first-order regime from the critical phase, and a stable zero at $g_\mathrm{DQCP}$ for the critical phase, which attracts all couplings $g>g_c$. 
At $g_\mathrm{DQCP}$, the anisotropy is relevant [inset of (b,i)] and drives a direct N\'eel--VBS transition.
In scenario (ii), the anisotropy is irrelevant around $g_\mathrm{SL}$ [inset of b(ii)] such that an SL phase separates the N\'eel and VBS phases. The unstable zero at $g_{\mathrm MC}$ marks the multicritical point.
In scenario (iii), the beta function approaches zero over an extended range of couplings without ever reaching it.



\paragraph*{RG-numerics and $Sp(2)$ critical behavior.}

  With the HMC simulations, we obtain unbiased estimates of the equal-time correlation functions over a wide range of system sizes. We characterize the critical behavior of our systems using conventional finite-size scaling, RG-invariant observables, and a finite-size beta function approach~\cite{luscherNumericalMethodCompute1991,hasenbuschCubicFixedPoint2023,hasenbusch$ensuremathphi^4$LatticeModel2024,Toldin2021Finite-size}. 

For the finite-size scaling analysis, we consider the equal-time correlator of the order parameter, $\mathcal{C}_A(\gamma_{12})=\langle n_A^\dagger(\mathbf r_1)n_A^{\phantom\dagger}(\mathbf r_2)\rangle$, where $n_A$ is the component of the fermion-bilinear density in the traceless rank-two antisymmetric representation of $\mathrm{Sp}(N)$ and $\gamma_{12} = \arccos\!\left(\hat{\mathbf r}_1\cdot\hat{\mathbf r}_2\right)$ the angular separation for two points on the sphere at positions $\mathbf{r}_1$ and $\mathbf{r}_2$. For $N=2$, its five components form the $\mathrm{SO}(5)$ vector combining the N\'eel and VBS order parameters. Since the Hamiltonian is rotationally invariant, $\mathcal{C}_A$ can only depend on $\gamma_{12}$, which is related to the chord distance
$\left|\mathbf{r}_2 - \mathbf{r}_1\right|=2R\sin(\gamma_{12}/2)$. In a symmetry-broken phase, long-range order implies that $\mathcal{C}_A$ approaches a nonzero constant at large distances, $\gamma_{12}\approx \pi$. In the critical phase, $\mathcal{C}_A$ decays as a power law in $\left|\mathbf{r}_2 - \mathbf{r}_1\right|$. To distinguish between these two limits, we define the dimensionless ratio
\begin{equation}
    Q_{\gamma,\gamma'} = \frac{\mathcal{C}_A(\gamma\pi)}{\mathcal{C}_A(\gamma'\pi)},
    \label{eq: dimensionless ratio coupling}
\end{equation}
which we use as a renormalized coupling proxy, where $\gamma>\gamma'\in(0,1]$ and the choice of the angles in the numerator and denominator is somewhat arbitrary (see Supplemental Material for further details~\cite{supmat}).  
The ratio approaches 1 in the thermodynamic limit in case of long-ranged correlations, i.e., spontaneous symmetry breaking, and vanishes for short-ranged correlations.
At a scale-invariant fixed point, it instead converges to a size-independent value $0< Q_{\gamma,\gamma'}^\ast < 1$, set by the scaling dimension of the order parameter and bounded from above by unitarity (see End Matter). Curves for different system sizes
therefore cross near a critical point, providing a standard
finite-size signature of second-order phase transitions~\cite{campostriniFinitesizeScalingQuantum2014,Toldin2021Finite-size}. 
A slow RG flow, however, can produce finite-size crossings that persist at large system sizes and drift only weakly with system size, obscuring the distinction between a conformal fixed point and extended slow flow.

In Fig.~\ref{fig: figure 2}(a), we analyze $Q_{7/8,3/8}$ for the $\mathrm{Sp}(2)$ theory. For all couplings, this dimensionless ratio increases for all systems up to $\Norb=193$. This indicates that long-distance correlations become progressively stronger as the infrared limit is approached. In particular, the flow is towards the symmetry-broken limit $Q_{7/8,3/8} \to 1$ and not a finite-size crossing that would indicate a scale-invariant fixed point.  
We show complementary results of other $Q_{\gamma,\gamma'}$ correlators in the Supplemental Material~\cite{supmat} as well as momentum-space based ratios, which tend to be more sensitive to short-ranged correlations, in the End Matter. 
All lead to the same conclusion and are consistent with the previous observations that some of us made in Ref.~\cite{huffmanGeneralizingDeconfinedCriticality2026}, based on system sizes up to $\Norb = 21$. 

To characterize the RG flow directly, we next adapt the finite-size beta function method of Hasenbusch~\cite{hasenbuschCubicFixedPoint2023,hasenbusch$ensuremathphi^4$LatticeModel2024} to our fuzzy-sphere Hamiltonian. 
We calculate the beta function $\beta_g(g)$, cf. Eq.~\eqref{eq: beta function definition}, numerically using two complementary estimators~\cite{hasenbuschCubicFixedPoint2023,hasenbusch$ensuremathphi^4$LatticeModel2024}. The first estimator is based on a finite-difference calculation
\begin{equation}
    \beta_{g}^{\rm fd}(g_{\mathrm av})=
    \frac{g(\ell')-g(\ell)}{\ln \ell' - \ln \ell}, \ 
    \label{eq: beta finite difference}
\end{equation}
 for two RG length scales $\ell$ and $\ell'$ and $g_{\mathrm av} =\left[g(\ell)+g(\ell')\right]/2.$
Thus, $\beta_{g}^{\mathrm fd}$ is a discrete estimator of $d g/d\ln\ell$. 
Crucially, $\beta_{g}^{\mathrm fd}$ corresponds to the RG derivative, Eq.~\eqref{eq: beta function definition}, in the continuous-size limit. The second estimator reduces the noise of pairwise finite differences by extracting the local RG slope from several system sizes simultaneously~\cite{hasenbusch$ensuremathphi^4$LatticeModel2024}. For fixed microscopic coupling $\theta$, we fit the data within a set of system sizes 
$\left\{\ell', \ell'', \ell''',\ldots\right\}$
to 
\begin{equation}
  \ln g(\ell^i,\theta) = \ln a + \frac{\beta_{g}^{\rm fit}(g_{\mathrm av})}{g_{\mathrm av}}\,\ln \ell^i ,
    \label{eq: beta function fitted}
\end{equation}
with $g_{\mathrm av}= \left[g(\ell^{\min}) + g(\ell^{\max})\right]/2$ and $a$ a nonuniversal constant. If $\beta_g/g = d\ln g/d\ln\ell$ is approximately constant across the window, $g$ follows a power law in $\ell$, and the fitted slope is the window average of $\beta_g/g$, assigned to the mean coupling $g_{\mathrm av}$ as in Eq.~\eqref{eq: beta finite difference}. 

For our analysis, we follow Ref.~\cite{hasenbusch$ensuremathphi^4$LatticeModel2024} and assume that a single parameter controls the low-energy RG flow. To monitor this, we use an RG-invariant quantity, $\bar{g} = 1-Q_{\gamma,\gamma'}$, that quantifies the tendency towards symmetry breaking and thus behaves analogously to $g$ in NLSM--WZW, see End Matter. 
The RG length scale $\ell=R/l_B=\sqrt{\Norb}$ is given by the sphere radius such that increasing $\Norb$ corresponds to flowing toward larger length scales. 



In Fig.~\ref{fig: figure 2}(b), we extract the RG flow using the two beta function estimators for $\bar{g}\equiv 1- Q_{7/8,3/8}$.  
We observe that for all size pairs considered, the 
finite-difference beta function is strongly suppressed over an extended range of the renormalized coupling, misses the predicted multicritical fixed point (pink star) from bootstrap~\cite{liDecodingSO5Deconfined2026a}, and has no zero at $\bar{g} > 0$ as the system size increases. To complement the pairwise estimates, we also use the fit-based estimator of Eq.~\eqref{eq: beta function fitted}. This estimator likewise reveals a broad regime of slow running without a persistent zero, a conclusion that is robust against variations in the range of system sizes included in the fit.

Taken together, the various correlation ratios and beta-function analyses over these sizes and couplings consistently exclude the behavior expected of an $\mathrm{SO}(5)$-symmetric real fixed point. Instead, the $N = 2$ model exhibits a broad regime with slow but finite RG flow towards a state with spontaneously broken $\mathrm{SO}(5)$ symmetry.
We therefore identify the observed behavior with slow flow rather than genuine criticality. 

\paragraph*{Fixed-point evolution in $\mathrm{Sp}(N)$.}
\begin{figure}
\includegraphics[width=8.6cm]{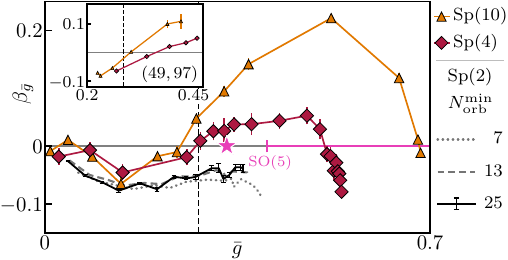}
	\caption{\textit{Evolution of the beta function with flavor number $N$.} Finite-difference beta function estimates $\beta_{\bar{g}}^{\rm fd}$ 
    for $\mathrm{Sp}(10)$ and $\mathrm{Sp}(4)$ for $(\Norb,\Norb') = (19,21)$ and fitted beta function $\beta_{\bar{g}}^{\rm fit}$
    for $\mathrm{Sp}(2)$ and system sizes $\left\{N_{\rm orb}^{\rm min},\ldots,193\right\}$. 
    We set $\bar{g}\equiv 1-Q_{7/8,1/2}$. The black dashed line, pink star and solid line indicate the unitarity bound, and bootstrap results as in Fig.~\ref{fig: figure 2}.
    Inset: same finite difference estimate for the larger pair ($\Norb$,$\Norb'$)=(49,97).  Complementary results for other system sizes are presented in the End Matter.}
	\label{fig: figure 3}
\end{figure}
 As previously discussed, the Hamiltonian construction, cf. Eq.~\eqref{eq: Hamiltonian}, naturally generalizes to arbitrary $\mathrm{Sp}(N)$-symmetric models. In a previous work on the same fuzzy-sphere models, some of us identified stable conformal fixed points for
$N\geq4$, consistent with the proposed conformal regime of
$\mathrm{SU}(2)$ $\mathrm{QCD}_3$~\cite{huffmanGeneralizingDeconfinedCriticality2026}. Here, we examine the origin of the slow flow behavior observed at $N = 2$ by comparing the finite-size RG flows for larger $N$, see Fig.~\ref{fig: figure 3}. For $\mathrm{Sp}(10)$ and $\mathrm{Sp}(4)$, the beta function exhibits
two robust zeros. For couplings below the first zero, $\beta_{\bar g} < 0$ so $\bar{g}$ decreases and the flow runs towards $Q_{7/8,1/2} \to 1$, i.e., towards the symmetry-broken regime. This zero is therefore an unstable fixed point that separates this regime from the conformal phase, while the second, IR-stable, zero is the conformal fixed point governing that phase. As real fixed points of a unitary model, both zeros must respect unitarity bounds~\cite{polandConformalBootstrapTheory2019,rychkovNewDevelopmentsNumerical2024}. We note that the unstable critical point violates this bound for small sizes ($\Norb$, $\Norb'$)=(19,21), but respects it for ($\Norb$, $\Norb'$)=(49,97), see inset of Fig.~\ref{fig: figure 3}. This indicates that the violation is a finite-size effect. Crucially, the  separation between the two zeros decreases between $N=10$ and $N=4$. The $\mathrm{Sp}(2)$ data are also included to emphasize that, for that theory, there are no zeros other than the one for the $\mathrm{SO}(5)$-broken phase, with the beta function remaining  small over an extended coupling interval.

\textit{Discussion.}
The evolution of $\beta_{\bar g}$ with $N$ in Fig.~\ref{fig: figure 3} points to fixed-point annihilation as the origin of the slow flow  in the  $\mathrm{Sp}(2)$ model. At a critical $N_c\in(2,4)$, the two real zeros merge, and below $N_c$ they continue as a complex-conjugate pair. Along the real coupling axis, the beta function then no longer crosses zero but retains a (shallow) extremum close to it. Since our simulations access only real couplings, the complex pair of fixed points cannot be observed directly. Instead, its presence is inferred from the disappearance of the real zeros and the resulting slow flow at $N=2$. A possible alternative to this fixed-point annihilation explanation involves a real fixed point inaccessible to the $\bar{g}$ couplings available in the fuzzy sphere $\mathrm{SO}(5)$-symmetric model.

Close to an annihilation point, the RG flow ``walks''~\cite{kaplanConformalityLost2009,nahumDeconfinedQuantumCriticality2015,wangDeconfinedQuantumCritical2017,Gorbenko2018Walking,gorbenkoWalkingWeakFirstorder2018,zhouSO5DeconfinedPhase2024}. The coupling traverses the region of small beta function slowly and the system mimics criticality over a large but finite range of length scales before the RG flow eventually runs away. A related slow-flow mechanism is the ``Nordic walking'' behavior~\cite{hawashinNordicwalkingMechanismIts2025}. 
Here, 
the beta function is small, monotonic, and nearly flat over an extended range of couplings, so that the coupling runs approximately logarithmically with the length scale, faster than in the walking scenario but still much slower than generic running. In both cases, the transition is weakly first order with a large but finite correlation length, corresponding to scenario (iii) of Fig.~\ref{fig: figure 1}. 

It has been conjectured that the NLSM--WZW with $\mathrm{SO}(5)$ symmetry and the 2-flavor $\mathrm{SU}(2)$-QCD$_3$~\cite{banksPhaseStructureVectorlike1982,dagottoScreeningChiralSymmetry1991,karthikScaleinvarianceScalebreakingParityinvariant2018,komargodskiSymmetryBreakingScenario2018} flow to the same strong coupling IR-fixed point, $g_\mathrm{DQCP}$. More generally, the $\mathrm{Sp}(N)$ NLSM--WZW and $N$-flavor $\mathrm{SU}(2)$-QCD$_3$ are therefore considered IR-dual. Similarly, the NLSM--WZW is IR-dual to QCD$_3$--Gross--Neveu at the repulsive fixed point, $g_c$.
Hence, our results are consistent with an $N_c\in (2,4)$ for the conformal window of $\mathrm{SU}(2)$-QCD$_3$, i.e., 2-flavor QCD$_3$ is unstable towards spontaneous symmetry breaking at low energies and cannot describe a genuine DQCP.

In conclusion, we studied the infrared RG flow of the fuzzy-sphere NLSM with a WZW term. Using HMC, we accessed large system sizes and directly estimated the beta function with a finite-size RG analysis. For $\mathrm{Sp}(2)$, we find no symmetric real fixed point but a broad regime of slow flow. For $\mathrm{Sp}(4)$ and $\mathrm{Sp}(10)$, we find two nontrivial fixed points, one stable and one unstable.  Their separation decreases with decreasing $N$, pointing to fixed-point annihilation into a complex-conjugate pair. 
The apparent scale invariance and emergent $\mathrm{SO}(5)$ symmetry of the N\'eel--VBS transition thus follow from slow flow near the annihilation point rather than from a genuine DQCP.

\smallskip
\textit{Acknowledgments.} We thank Zheng Zhou (\begin{CJK*}{UTF8}{gbsn}周正\end{CJK*}), Yin-Chen He, Wei Zhu, Josef Willsher, Bilal Hawashin, and Michael Scherer for fruitful discussions. We developed the HMC algorithm within the ALF package~\cite{bercxALFAlgorithmsLattice2017,assaadALFAlgorithmsLattice2022}. ALF is available at~\href{https://github.com/ALF-QMC/ALF}[https://github.com/ALF-QMC/ALF]. The WIGXJPF library was used for the $3j$-symbols~\cite{Johansson_2016}. Numerical simulations were performed on the MPCDF HPC cluster and using the Wake Forest University (WFU) High Performance Computing Facility, a centrally managed computational resource available to WFU researchers including
faculty, staff, students, and collaborators. 

The authors used Claude and ChatGPT during the preparation of this manuscript to improve
readability and assist with code optimization and plotting. The authors assume full responsibility for the scientific content and accuracy of this work.

%

\appendix

\newpage
\section*{END MATTER}

\subsection*{Unitarity bounds}
At a conformal fixed point, the equal-time two-point function of a scalar primary of dimension $\Delta_A$ on the sphere depends only on the chord distance, $\mathcal{C}_A(\gamma\pi)\propto\left[2R\sin(\gamma\pi/2)\right]^{-2\Delta_A}$~\cite{cardyConformalInvarianceUniversality1984,cardyUniversalAmplitudesFinitesize1985}. The correlation ratio then takes the size-independent value
\begin{equation}
Q^\ast_{\gamma,\gamma'}=
\left[\frac{\sin(\gamma'\pi/2)}{\sin(\gamma\pi/2)}\right]^{2\Delta_A}.
\label{eq: Q fixed point}
\end{equation}
Since $\gamma>\gamma'$, $Q^\ast$ decreases with $\Delta_A$, and the scalar unitarity bound $\Delta_A\geq1/2$ implies $Q^\ast_{\gamma,\gamma'}\leq\sin(\gamma'\pi/2)/\sin(\gamma\pi/2)$. Dashed black lines in the respective Figures mark this bound. Any real fixed point of a unitary theory must lie within this bound~\cite{polandConformalBootstrapTheory2019,rychkovNewDevelopmentsNumerical2024}.
Similarly, we mark the bootstrap results: (i) a stable SO(5) symmetric CFT that does not exhibit a relevant $\mathrm{SO}(5)$ singlet using $\Delta_A\geq0.79$~\cite{liBootstrappingConformalQED32022}, and (ii) an unstable CFT with one relevant SO(5) singlet $\Delta_A\simeq0.614$~\cite{liDecodingSO5Deconfined2026a}. Eq. \eqref{eq: Q fixed point} allows us to relate universal scaling dimensions to our non-universal $\bar{g}$.

\subsection*{Finite-size behavior of the correlation ratio}
Previous works~\cite{chenPhases$2+1mathrmD$SO52024,chenEmergentConformalSymmetry2024,daliaoNumericalEvidenceCritical2026} use the structure-factor ratio
\begin{equation}
R_A = 1 - \frac{S_A(l=1)}{S_A(l=0)} \label{eq: correlation ratio}
\end{equation}
to locate the transition on the fuzzy sphere, identifying crossings between different system sizes with an RG-invariant critical point. In the thermodynamic limit, $R_A\to 1 (0)$ in a long-(short-)ranged phase. However, its finite-size behavior contains analytic short-distance contributions that are not captured by the leading scaling form. Below, we analyze these contributions in detail and construct ratios in which they cancel.

The momentum-space analog of $R_A$ is the conventional correlation ratio $R_{\boldsymbol{q}} = 1 - S(\mathbf{q}+\Delta\mathbf{q})/S(\mathbf{q})$, with ordering momentum $\mathbf{q}=0$ and smallest nonzero momentum $\Delta\mathbf{q}$. On the sphere, $l=0$ is the uniform mode and $l=1$ the lowest nonzero angular-momentum 
mode, motivating $R_A$ as the corresponding finite-size  coupling. In an ordered phase, $S_A(l=0)$ dominates and $R_A \to 1$, while in a short-ranged phase $S_A(l)$ becomes independent of $l$ at small $l$ and $R_A\to0$.

However, at finite size, the structure factors contain long- and short-distance contributions. Short-range contact terms in $\mathcal{C}_A$,  $\propto\delta^2(\mathbf r_1-\mathbf r_2)$ and $\nabla^2\delta^2(\mathbf r_1-\mathbf r_2)$, contribute analytically through $-\nabla^2 Y_{lm}=l(l+1)/R^2\,Y_{lm}$, while the scaling part contributes $\propto R^{4-2\Delta_A}$,
\begin{align}
S_A(l) ={}& R^{2}B_{A,0}(g)
+ B_{A,2}(g)\,l(l+1) \nonumber\\
&+ Z_A^2 R^{4-2\Delta_A}\Phi_{A,l}(x)
+ \ldots,
\label{eq: structure factor expansion}
\end{align}
where $x=(g-g_c)R^{1/\nu}$. The analytic background 
produces finite-size corrections to $R_A$ of relative order $R^{-2+2\Delta_A}$. More generally,
\begin{align}
R_A(g,R) ={}& \mathcal{F}_A(x)
+ R^{-2+2\Delta_A}\mathcal{G}_A(x) \nonumber\\
&+ R^{-\omega}\mathcal{H}_A(x) + \ldots.
\label{eq: R scaling corrections}
\end{align}
For the proposed $\mathrm{SO}(5)$ vector scaling dimension $\Delta_A \simeq 0.52$, the correction behaves as $R^{-0.96}$, vanishing asymptotically but sufficiently slowly that sizeable corrections remain over the accessible system sizes.
\begin{figure}
\centering\includegraphics[width=8.6cm]{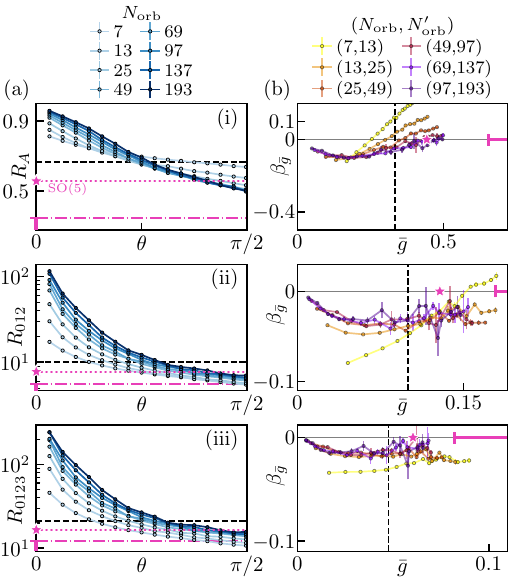}
	\caption{\textit{Structure-factor ratios for $Sp(2)$}.
    (a) Correlation ratios (i) $R_A$, cf. Eq.~\eqref{eq: correlation ratio}, (ii) $R_{012}$, cf.~Eq.~\eqref{eq: Q012} and (iii) $R_{0123}$, cf. Eq.~\eqref{eq: Q0123}. (b) Corresponding numerical beta function estimator $\beta_{\bar{g}}^{\rm fd}$ 
    for $\bar{g} \equiv 1-R_A, 1/R_{012}, 1/R_{0123}$, respectively. The dashed lines indicate the unitarity bounds.}
	\label{fig: figure e1}
\end{figure}
In Fig.~\ref{fig: figure e1}(a,i), we observe that the crossings visible at smaller system sizes drift systematically to larger $\theta$ as $\Norb$ increases, and are not resolved for the largest system sizes. This drift is consistent with the expected finite-size corrections and does not support an interpretation as a stable scale-invariant fixed point. In Fig.~\ref{fig: figure e1}(b,i), we show the corresponding finite-difference beta function estimator, cf. Eq.~\eqref{eq: beta finite difference}, for $\bar{g} \equiv 1-R_A$. Zeros are present but drift to larger $\bar{g}$ with increasing system size and are not resolved for the largest systems, consistent with our conclusion in the main text. 

However, the behavior of $R_A$ alone does not distinguish whether the loss of the crossing is caused by the analytic background or the absence of an underlying scale-invariant fixed point. To separate these possibilities, we construct combinations of neighboring angular momentum channels that explicitly eliminate the first terms in the short-distance expansion. More precisely, we consider the correlation ratios
\begin{subequations}
\begin{align}
R_{012} ={}&
2\frac{S_A(0)-S_A(1)}
       {S_A(1)-S_A(2)},
\label{eq: Q012}\\
R_{0123}
={}&
5\frac{2S_A(0)-3S_A(1)+S_A(2)}
       {3S_A(1)-5S_A(2)+2S_A(3)}. \label{eq: Q0123}
\end{align}
\label{eq: background-canceling ratios}
\end{subequations}
The first finite difference entering $R_{012}$ eliminates the constant
analytic background $B_{A,0}$ in
Eq.~\eqref{eq: structure factor expansion}, while the second finite
difference entering $R_{0123}$ eliminates both $B_{A,0}$ and the second
term $B_{A,2}l(l+1)$. These observables therefore provide a
complementary test of whether the crossings of $R_A$ can be interpreted
as evidence for a scale-invariant fixed point. For a correlator governed by a single scalar primary of scaling dimension
$\Delta_A$, the two ratios reduce to
\begin{equation}
R_{012}=2\frac{3-\Delta_A}{\Delta_A},
\qquad
R_{0123}=3\frac{4-\Delta_A}{\Delta_A}.
\label{eq: background-canceling primary values}
\end{equation}
As for $Q_{\gamma,\gamma'}$ (see discussion above), the unitarity bound $\Delta_A \geq 1/2$ implies $R_{012}\leq 10$ and $R_{0123}\leq 21$.

In Fig.~\ref{fig: figure e1}(a,ii) and (a,iii), we observe that removing the analytic background changes the finite-size behavior qualitatively. In contrast to $R_A$, $R_{012}$ and $R_{0123}$ do not exhibit a crossing between different system sizes beyond $\Norb=7$ at any coupling. Instead, both ratios increase monotonically with $\Norb$ over the full range of couplings. We conclude that the crossings observed in $R_A$ originate from the analytic short-distance background rather than from a scale-invariant fixed point. The corresponding finite-difference beta functions, cf. Fig.~\ref{fig: figure e1}(b,ii) and (b,iii) support this conclusion. Apart from the smallest pair $(7,13)$, the estimators do not exhibit a zero that persists with increasing system size. Therefore, all observables consistently indicate slow but finite RG flow without a stable real fixed point.

\begin{figure}
\centering\includegraphics[width=8.6cm]{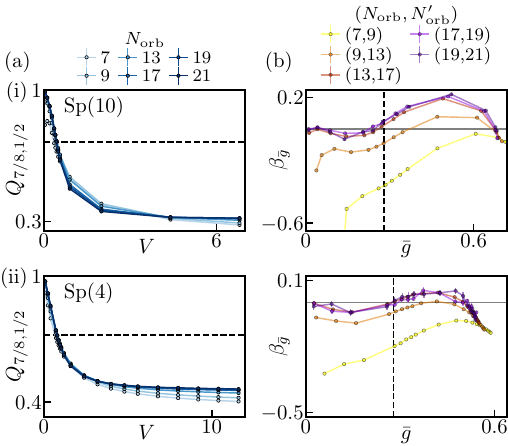}
	\caption{\textit{Critical behavior of $Sp(N)$.} (a) Dimensionless correlator, cf. Eq.~\eqref{eq: dimensionless ratio coupling}, where $U = 1$ is the energy unit. (b) Finite-difference beta function $\beta_{\bar{g}}^{\rm fd}$ 
    for $\bar{g} \equiv 1- Q_{7/8,1/2}$.
    Dashed lines indicate the unitarity bounds. The largest pair (19,21) in (b) corresponds to the data plotted in Fig.~\ref{fig: figure 3}.}
	\label{fig: figure e2}
\end{figure}

\subsection*{Numerical beta function}

The foundational equation relating renormalized \(2\)-point correlation functions $C_r$ of an operator $O$ to the renormalization group (RG) beta function is the Callan–Symanzik equation (also known as the Gell-Mann–Low or renormalization group equation),

\begin{equation}
\left[
    \ell \frac{\partial}{\partial \ell}
    + \sum_i \beta_i(\mathbf{g})
      \frac{\partial}{\partial g_i}
    - 2\gamma_O(\mathbf{g})
\right] C_r = 0,
\label{eq:callan-symanzik}
\end{equation}
with $O_0 = Z_O O_r$ and
\begin{equation}
\beta_i(\mathbf{g})
=
\left.
\frac{d g_i}{d \ln \ell}
\right|_{\mathrm{bare}}
,
\qquad
\gamma_O(\mathbf{g})
=
\left.
-\ell \frac{d \ln Z_O}{d \ell}
\right|_{\mathrm{bare}} .
\label{eq:anomalous-dimension}
\end{equation}
The anomalous-dimension term $\gamma_O$ cancels exactly for dimensionless ratios $R$, such as the real-space quantities $Q_{\gamma,\gamma'}$ or momentum-space ratios $R_i$.
We now assume the RG flow is controlled by a single coupling $g$.
At a fixed linear system size $L$, the ratio can be written as
\begin{equation}
    R(L) = \mathcal{R}(x,g(\ell)),\quad x=\frac{L}{\ell}.
\end{equation}
Using the definition of $x$, it is straightforward to show
\begin{equation}
    \left.\ell \frac{\partial}{\partial \ell}\right|_{L,g} = - \left. L \frac{\partial}{\partial L}\right|_{\ell,g}.
\end{equation}
Setting $\ell=L$, defining $F(g)=\mathcal{R}(1,g)$ and changing the renormalization scheme to $\bar{g}\equiv R = F(g)$, we get
\begin{equation}
    \beta_{\bar{g}}(\bar{g}) \equiv \left. \frac{d R}{d \ln \ell}\right|_{\ell=L} = \left[ \beta_g(g) F'(g) \right]_{g=F^{-1}(R)}.
\end{equation}
For $F$ monotonic, zeros of $\beta_{\bar g}$ and $\beta_g$ coincide $\bar{g}^* = g^* $, as well as their slope $\beta'_{\bar g}(\bar g^\ast)=\beta'_g(g^\ast)$.

\subsection*{Complementary $\mathrm{Sp}(4)$ and $\mathrm{Sp}(10)$ results.}
In Fig.~\ref{fig: figure 3}, we study the beta function evolution in the number of flavors $N$. In Fig.~\ref{fig: figure e2}, we complement the results with additional system sizes for $\mathrm{Sp}(4)$ and $\mathrm{Sp}(10)$. We observe that the system size $\Norb$ must be large enough to resolve the two nontrivial fixed points. 





\appendix
\
\newpage
\cleardoublepage
\setcounter{figure}{0}

{\onecolumngrid
\begin{center}
	\textbf{\normalsize Supplemental Material: Deconfined quantum critical points on the fuzzy sphere: absence of symmetric fixed points in the SO(5)~nonlinear sigma model with Wess--Zumino--Witten term}\\
	\vspace{3mm}
	\vspace{4mm}

\end{center}}
\twocolumngrid

\setcounter{equation}{0}
\setcounter{section}{0}
\setcounter{figure}{0}
\setcounter{table}{0}
\setcounter{page}{1}
\makeatletter
\renewcommand{\bibnumfmt}[1]{[#1]}
\renewcommand{\citenumfont}[1]{#1}

\setcounter{enumi}{1}
\renewcommand{\theequation}{S\arabic{equation}}
\renewcommand{\thefigure}{S\arabic{figure}}
\renewcommand{\thetable}{S\arabic{table}}

\makeatother

\section{Fuzzy-sphere regularization}

The main text introduces the projected Hamiltonian, Eq.~\eqref{eq: Hamiltonian}, which serves as the starting point for all simulations. In the following, we briefly review its construction within the fuzzy-sphere regularization and define the projected operators entering the Hamiltonian. We closely follow the notation of Refs.~\cite{zhuUncoveringConformalSymmetry2023,huffmanGeneralizingDeconfinedCriticality2026}.

The construction starts from $N_f=2N$ flavors of fermions moving on a sphere with a magnetic monopole carrying $4\pi s$ flux at the center. The monopole gives rise to highly degenerate Landau levels. Throughout this work, the gap to higher Landau levels is assumed to be much larger than all interaction scales, allowing the dynamics to be projected onto the lowest Landau level (LLL). The LLL contains $N_{\rm orb}=2s+1$
degenerate orbitals for each fermionic flavor. The sphere radius is chosen as
$\sqrt{N_{\rm orb}}$ such that the density of the LLL orbitals remains constant in the thermodynamic limit. The projected fermion field is expanded in the LLL basis as
\begin{equation}
\psi_i(\mathbf r) = \frac{1}{R}\sum_{m=-s}^{s}Y^{(s)}_{sm}(\mathbf r)c_{mi},
\end{equation}
where $Y^{(s)}_{sm}$ are monopole spherical harmonics, $m=-s,\ldots,s$ labels the $\Norb=2s+1$ Landau orbitals, and $c_{mi}$ annihilates a fermion with flavor index $i$ in orbital $m$. The $2N$ flavors form the fundamental representation of $\mathrm{Sp}(N)$. The microscopic Hamiltonian, Eq.~\eqref{eq: Hamiltonian}, is written in terms of the angular-momentum components of the projected density and pairing operators,
\begin{align}
n_{lm} &=\sum_{m_1,m_2}\Lambda^{(n)\,lm}_{m_1m_2}c^\dagger_{m_1i}c_{m_2i}^{\phantom\dagger},
\\
\Delta_{2s,m}&=\frac{1}{2}\sum_{m_1,m_2}\Lambda^{(\Delta)\,2s,m}_{m_1m_2}c_{m_1i}\Omega_{ij}c_{m_2j},
\end{align}
where repeated flavor indices are summed over and
\begin{equation}
\Omega=I_N\otimes i\sigma_y
\end{equation}
is the invariant antisymmetric tensor of $\mathrm{Sp}(N)$.

The operators $n_{lm}$ transform as spherical tensors of angular momentum $l=0,\ldots,2s$, while the pairing operators $\Delta_{2s,m}$ transform in the maximal angular-momentum channel $l=2s$. The matrices $\Lambda^{(n)}$ and $\Lambda^{(\Delta)}$ are determined by the Clebsch--Gordan decomposition of the monopole harmonics and project fermionic bilinears onto the corresponding irreducible representations of SO(3). The orbital matrices read~\cite{huffmanGeneralizingDeconfinedCriticality2026}
\begin{widetext}
\begin{subequations}
\begin{align}
\Lambda^{(n)\,lm}_{m_1m_2}&=(-1)^{s+m_2}(2s+1)\sqrt{\frac{2l+1}{4\pi}}
\begin{pmatrix}s & l & s\\m_1 & m & -m_2\end{pmatrix}
\begin{pmatrix}
s & l & s\\
s & 0 & -s
\end{pmatrix},
\\
\Lambda^{(\Delta)\,2s,m}_{m_1m_2}&=\frac{2s+1}{\sqrt{4\pi(4s+1)}}\langle s,m_1;s,m_2\mid 2s,m\rangle = (-1)^m\frac{2s+1}{\sqrt{4\pi}} \begin{pmatrix}s & s & 2s\\m_1 & m_2 & -m\end{pmatrix}.
\end{align}\label{eq: Lambda matrices}
\end{subequations}
\end{widetext}
Here, the parentheses denote Wigner $3j$ symbols and $\langle s,m_1;s,m_2\mid 2s,m\rangle$ is a Clebsch--Gordan coefficient. The monopole harmonics are
normalized with respect to the solid-angle measure, $\int d\Omega\,|Y^{(q)}_{jm}(\Omega)|^2=1$.

\section{Hybrid Monte Carlo simulations}
\label{sec:HMC}

In this Section, we provide additional details on the quantum Monte Carlo method used to simulate the fuzzy-sphere Hamiltonian introduced in Eq.~\eqref{eq: Hamiltonian} of the main text. We first summarize the auxiliary-field representation of the partition function and the origin of the absence of a fermion sign problem. We then describe the HMC update and the numerical optimizations employed to reduce the computational cost of the molecular-dynamics evolution.

\subsection{Auxiliary-field representation}
The fuzzy-sphere regularization maps the continuum NLSM--WZW theory onto a finite-dimensional fermionic Hamiltonian containing quartic interactions. At inverse temperature $\beta$, the corresponding partition function is
\begin{equation}
    Z=\Tr\left(e^{-\beta H}\right).
\end{equation}
We discretize the imaginary-time interval into $L_\tau$ slices of width $\Delta\tau=\beta/L_\tau$ and apply a Trotter--Suzuki decomposition of the imaginary-time evolution operator. The resulting expression can be written as a coherent-state path integral over Grassmann fields. A Hubbard--Stratonovich transformation is then used to decouple the quartic interactions, introducing auxiliary bosonic fields $\phi_i(\tau)$, where the compound index $i$ labels the interaction channel and all remaining spatial, orbital, and flavor indices.

For a fixed auxiliary-field configuration, the fermionic action is quadratic and the Grassmann variables can therefore be integrated out exactly. This gives
\begin{equation}
    Z=\int\mathcal{D}\phi e^{-S_{\mathrm B}[\phi]}\det M[\phi]=\int\mathcal{D}\phi\; e^{-S_{\mathrm{eff}}[\phi]},
    \label{eq: Z_effective}
\end{equation}
with
\begin{equation}
    S_{\mathrm{eff}}[\phi]=S_{\mathrm B}[\phi]-\ln\det M[\phi]. \label{eq: effective action}
\end{equation}
Here, $S_{\mathrm B}$ denotes the purely bosonic action generated by the Hubbard--Stratonovich transformation, while $M[\phi]$ is the fermion matrix associated with the quadratic fermionic action.

The antiunitary particle-hole symmetry of the microscopic Hamiltonian is preserved by the auxiliary-field decomposition used here. It constrains the spectrum of $M[\phi]$ such that its eigenvalues occur in symmetry-related pairs, resulting in
\begin{equation}
    \det M[\phi]\geq 0
\end{equation}
for every auxiliary-field configuration. Consequently, the integrand in Eq.~\eqref{eq: Z_effective} defines a nonnegative statistical weight and the model can be simulated without a fermion sign problem. The precise pairing relation and its dependence on the chosen Hubbard--Stratonovich decomposition are discussed in Ref.~\cite{huffmanGeneralizingDeconfinedCriticality2026}.

\subsection{HMC updates}
Previous simulations of the fuzzy-sphere Hamiltonian employed sequential auxiliary-field updates~\cite{hofmannQuantumMonteCarlo2024,huffmanGeneralizingDeconfinedCriticality2026}, in which individual field variables were proposed and accepted one at a time. The computational cost of such local updates scales as $\mathcal{O}(\Norb^4)$, which significantly limits the system sizes that can be considered. Moreover, local updates may suffer from long autocorrelation times close to criticality.

HMC instead proposes a simultaneous update of the complete auxiliary-field configuration~\cite{duaneHybridStochasticDifferential1985,duaneHybridMonteCarlo1987,scalettarHybridMoleculardynamicsAlgorithm1987}, with computational cost scaling $\mathcal{O}(\Norb^3)$. To this end, we introduce fictitious momenta $\pi_i$ conjugate to the fields $\phi_i$ and define the extended classical Hamiltonian
\begin{equation}
    \mathcal{H}(\phi,\pi)= \frac{1}{2} \sum_i \pi_i^2 + S_{\mathrm{eff}}[\phi].
    \label{eq:HMC_Hamiltonian}
\end{equation}
The momenta are independently drawn from a Gaussian distribution at the beginning of each trajectory. A new field configuration is then proposed by evolving $(\phi,\pi)\to(\phi',\pi')$ for a fictitious molecular-dynamics time according to Hamilton's equations,
\begin{subequations}
\label{eq: classical EOM}
\begin{align}
    \frac{d\phi_i}{dt} &=\frac{\partial\mathcal H}{\partial\pi_i}  = \pi_i,
    \\
    \frac{d\pi_i}{dt}&=-\frac{\partial\mathcal H}{\partial\phi_i}=-\frac{\partial S_{\mathrm{eff}}}{\partial\phi_i}.
\end{align}
\end{subequations}
We integrate these equations using a reversible, volume-preserving leapfrog integrator~\cite{duaneHybridMonteCarlo1987}. 
This integrator conserves the (artificial) Hamiltonian $\mathcal{H}$ only up to finite-step integration errors. Exact sampling is restored through a Metropolis accept--reject step, in which the proposed configuration is accepted with probability
\begin{equation}
P_{\mathrm{acc}}(\phi,\phi') = \min\left[1, e^{-\mathcal H(\phi',\pi') + \mathcal H(\phi,\pi)}\right].
\label{eq: HMC acceptance}
\end{equation}
In this way, detailed balance is ensured despite the approximate molecular dynamics integration~\cite{duaneHybridMonteCarlo1987}.

To evaluate the force $F_i=-\partial S_{\mathrm{eff}}/\partial\phi_i$ in Eq.~\eqref{eq: classical EOM}, we use
\begin{equation}
    \frac{\partial S_{\mathrm{eff}}}{\partial\phi_i} = \frac{\partial S_{\mathrm B}}{\partial\phi_i}-
    \Tr\left[ M^{-1}\frac{\partial M}{\partial\phi_i}\right].
    \label{eq:fermionic_force_trace}
\end{equation}
Evaluating the fermionic contribution in the second term dominates the computational cost. We compute it directly from the equal-time Green's function~\cite{beylRevisitingHybridQuantum2018,assaadALFAlgorithmsLattice2022}.

In our implementation, $\det M[\phi]=\det[1+B(\beta,0)]$, where $B(\beta,0)=\prod_\tau B_\tau$ is the time-ordered product of single-particle propagators. For a multistage Trotter decomposition, we let $\tau$ label the individual substeps. Denoting by $G(\tau)$ the equal-time Green's function immediately before $B_\tau$ acts, we obtain
\begin{equation}
    \frac{\partial S_{\mathrm{eff}}}{\partial\phi_i(\tau)}
    = \phi_i(\tau) - \Tr\left\{[1-G(\tau)]B_\tau^{-1}
    \frac{\partial B_\tau}{\partial\phi_i(\tau)}\right\},
    \label{eq:fermionic_force}
\end{equation}
where $S_{\mathrm B}=\frac{1}{2}\sum_{\tau,i}\phi_i(\tau)^2$ and the trace includes all $N$ identical flavor blocks. We compute $G(\tau)$ by numerically stabilized propagation. At fixed $N$, each force evaluation costs $\mathcal{O}(L_\tau\,\Norb^3)$ operations and is free of stochastic noise.

Because HMC updates all auxiliary-field variables along a single global trajectory, it avoids performing a separate determinant update for every local field proposal. For fermion matrices $\Lambda$ of extensive rank, i.e. $\operatorname{rank}(\Lambda)
\propto N_{\rm orb}$ [cf.~Eq.~\eqref{eq: Lambda matrices}], the dominant matrix operations scale as $\mathcal O(N_{\rm orb}^3)$. By contrast, a sequential sweep containing $\mathcal O(N_{\rm orb})$ local updates may scale as $\mathcal O(N_{\rm orb}^4)$ in the absence of additional fast-update techniques. This reduction in asymptotic cost, together with the improved decorrelation produced by global trajectories, allows us to access substantially larger values of $N_{\rm orb}$ than in previous simulations.

\subsection{Accelerated propagation}
The dominant cost of an HMC trajectory arises from repeatedly constructing the imaginary-time propagators and evaluating the fermionic force. We therefore employ an accelerated propagation scheme that reduces the number of elementary matrix operations required at each molecular-dynamics step.

In a conventional factorized implementation, the interaction propagator is written as an ordered product
\begin{equation}
    B_\tau^{\mathrm{fac}} =
    \prod_{i=1}^{N_{\mathrm{fac}}} e^{g_i\phi_i(\tau)O_i},
    \label{eq:factorized_propagator}
\end{equation}
where $O_i$ are the single-particle matrices coupled to the auxiliary fields and the couplings $g_i\propto\sqrt{\Delta\tau}$ include the interaction strengths and the Trotter coefficients. Applying Eq.~\eqref{eq:factorized_propagator} requires a sequence of $N_{\mathrm{fac}}$ matrix operations for every propagation step.

Following Appendix~C of Ref.~\cite{hofmannMonteCarloTwisted2026}, we instead define the discretized partition function using a single exponential for all interaction channels within each substep,
\begin{equation}
    B_\tau=e^{A_\tau},\qquad A_\tau=\sum_i g_i\phi_i(\tau)O_i.
    \label{eq:effective_propagator}
\end{equation}
Since the $O_i$ generally do not commute, Eqs.~\eqref{eq:factorized_propagator} and~\eqref{eq:effective_propagator} differ at finite $\Delta\tau$. After integration over the auxiliary fields, both reproduce the imaginary-time evolution through first order in $\Delta\tau$.

The noncommutativity also enters the evaluation of the fermionic force. Differentiating Eq.~\eqref{eq:effective_propagator} gives
\begin{equation}
    \frac{\partial B_\tau}{\partial\phi_i(\tau)}
    = g_i\int_0^1 dx\,e^{(1-x)A_\tau}O_i e^{xA_\tau}.
    \label{eq:propagator_derivative}
\end{equation}
Inserting this expression into Eq.~\eqref{eq:fermionic_force} and using three-point Gauss--Legendre quadrature, we obtain
\begin{equation}
    F_i(\tau)\simeq -\phi_i(\tau)
    +g_i\sum_{j=1}^3 w_j\Tr\{[1-G_\tau(x_j)]O_i\},
    \label{eq:force_quadrature}
\end{equation}
where $G_\tau(x)=e^{xA_\tau}G(\tau)e^{-xA_\tau}$ is the equal-time Green's function at the fractional position $x$ within the substep. The quadrature nodes are $x_{1,3}=(1\mp\sqrt{3/5})/2$ and $x_2=1/2$, with weights $w_{1,3}=5/18$ and $w_2=8/18$. The Metropolis test in Eq.~\eqref{eq: HMC acceptance} uses the full action at both ends of the trajectory and thus corrects for errors from the force quadrature and the leapfrog integration at fixed $\Delta\tau$.

At each molecular-dynamics step, we construct $A_\tau$ once per substep and reuse the partial propagators in the force evaluation. This replaces the sequence of $N_{\mathrm{fac}}$ elementary propagations by a fixed number of dense matrix multiplications and substantially lowers the computational prefactor. In parallel, a related approach has been discussed in Ref.~\cite{daliaoNumericalEvidenceCritical2026}.

\subsection{Autotuning of the HMC parameters}

The efficiency of the HMC algorithm strongly depends on the molecular dynamics integration parameters, namely the leapfrog step size $\delta t_{\rm HMC}$ and the number of leapfrog steps $n_{\rm LF}$, which together define the trajectory length $\tau_{\rm traj}=n_{\rm LF}\delta t_{\rm HMC}$. The step size must be chosen sufficiently small to accurately integrate the Hamiltonian equations of motion, while remaining large enough to efficiently explore configuration space. Similarly, the trajectory length should be sufficiently long to generate decorrelated configurations without significantly reducing the acceptance probability.

To determine these parameters automatically, we employ an iterative autotuning procedure at the beginning of every simulation, closely following the strategy proposed in Ref.~\cite{luntsNonHertzMillisScalingAntiferromagnetic2023}. We first tune the leapfrog step size and then choose the number of steps.

\paragraph*{Optimization of the leapfrog step size.} The leapfrog step size is chosen by comparing two different ways of integrating trajectories of equal length. Specifically, we measure the acceptance probabilities $p(\delta t_{\rm HMC},2) \equiv \langle P_\text{acc}\rangle_{\delta t_{\rm HMC},2}$ and $p(2\delta t_{\rm HMC},1) \equiv \langle P_\text{acc}\rangle_{2\delta t_{\rm HMC},1}$ corresponding to two leapfrog steps of size $\delta t_{\rm HMC}$ and one leapfrog step of size $2\delta t_{\rm HMC}$, respectively, over a finite number of samples. We then evaluate the criterion
\begin{equation}
p(\delta t_{\rm HMC},2)<1-\left[1-p(2\delta t_{\rm HMC},1)\right]^2.
\label{eq:leapfrog_step_size}
\end{equation}
The left-hand side represents the probability of completing a trajectory of fixed length using two leapfrog steps, while the right-hand side corresponds to the probability of completing the same trajectory by performing two independent attempts with a single larger step. If Eq.~\eqref{eq:leapfrog_step_size} is satisfied, the current step size is unnecessarily conservative and we increase it according to
$\delta t_{\rm HMC}\rightarrow1.5\,\delta t_{\rm HMC}.$
Otherwise, the integration error is considered too large and the step size is reduced $\delta t_{\rm HMC}\rightarrow\delta t_{\rm HMC}/1.4$. We chose these numerical factors empirically.


\paragraph*{Optimization of the trajectory length.} After determining the leapfrog step size, we optimize the number of leapfrog steps. This parameter should be chosen as large as possible to maximize the exploration of configuration space while maintaining a sufficiently high acceptance probability.

Following Ref.~\cite{luntsNonHertzMillisScalingAntiferromagnetic2023}, we calculate the expected squared jump distance~\cite{meyerExploringHMCTrajectorylength2007,ostmeyerMinimalAutocorrelationHybrid2025},
\begin{equation}
J(n) = \left\langle|\phi-\phi'|^2\, P_{acc}
(\phi,\phi')\right\rangle_{\delta t_{\rm HMC},\,n_{\rm LF}=n},\label{eq:ESJD}
\end{equation}
and choose the optimal number of leapfrog steps $n$ as the value  maximizing $J(n)$.

To reduce the computational cost of the search, we start from $n_{\rm LF}=10$ and evaluate $J(n)$ in increments of five leapfrog steps using between 100 and 500 samples. The search is terminated once four consecutive evaluations return decreasing values of $J(n)$, which we take as evidence that the maximum has been passed.

\paragraph*{Thermalization.} Besides determining efficient HMC parameters, the autotuning procedure simultaneously thermalizes the auxiliary fields. Since every iteration consists of valid HMC trajectories, the fields evolve toward equilibrium while the integration parameters are optimized. As long as the initial guess for $\delta t_{\rm HMC}$ lies within a reasonable range, the procedure automatically converges to parameters that generate proposals sufficiently different from the current configuration while maintaining a high acceptance probability.

\subsection{Simulation parameters and thermalization}\label{sec:simulation_parameters}
We simulate the fuzzy-sphere Hamiltonian at half filling 
and choose the inverse temperature as $\beta=5\sqrt{2s+1}$ for $\mathrm{Sp}(2)$ and $\beta=15\sqrt{s}$ for $\mathrm{Sp}(4)$ and for $\mathrm{Sp}(10)$, keeping $\beta/R$ fixed as the system size increases. For a quantum critical point with dynamic exponent $z=1$, this keeps the aspect ratio of the space-time geometry fixed, as required for finite-size scaling at quantum phase transitions~\cite{campostriniFinitesizeScalingQuantum2014}. For the HMC simulations, the imaginary-time step is $\Delta\tau=0.1$ and numerical stabilization is performed every ten time slices.

The HMC parameters are selected using the autotuning procedure described above. We initialize the leapfrog step size $\delta t_{\rm HMC}$ at a sufficiently small value that the acceptance probability is approximately unity, and perform 20 tuning iterations according to Eq.~\eqref{eq:leapfrog_step_size}. We then assess thermalization by monitoring scalar observables while applying global quantum Monte Carlo and HMC updates. Once the system is deemed thermalized, we perform five additional step-size tuning iterations, followed by optimization of the number of leapfrog steps using the expected squared jump distance, Eq.~\eqref{eq:ESJD}.

\begin{figure}
\centering\includegraphics[width=8.6cm]{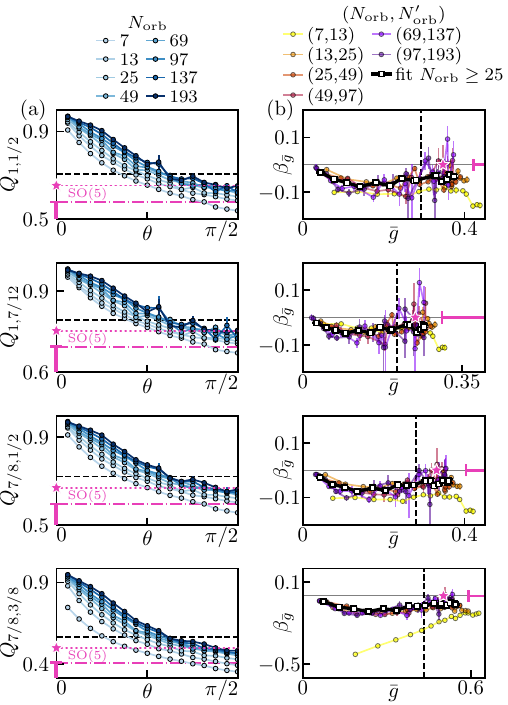}
	\caption{\textit{Comparison of correlation ratios.} (a) Different correlation ratios $Q_{\gamma,\gamma'}$ 
    and (b) corresponding finite-difference beta function $\beta_{\bar{g}}^{\rm fd}$ (circles) 
    and fitted beta function $\beta_{\bar{g}}^{\rm fit}$ (squares) 
    for $\bar{g} \equiv 1 - Q_{\gamma,\gamma'}$ and system sizes $\left\{25,\ldots,193\right\}$. All data are obtained from the same simulations used for Fig.~\ref{fig: figure 2} of the main text.}
	\label{fig: figure s1}
\end{figure}
\subsection{Dimensionless correlators $Q_{\gamma,\gamma'}$}
In the main text, we conclude that the $\mathrm{Sp}(2)$ nonlinear sigma model with a WZW term studied in this work does not exhibit a stable real fixed point. We draw this conclusion based on the correlation ratio $Q_{7/8,3/8}$ of Eq.~\eqref{eq: dimensionless ratio coupling}. Rotational invariance implies $\langle n^{A\dagger}_{lm}\, n^{A}_{l'm'}\rangle=\delta_{ll'}\delta_{mm'}\,S_A(l)$, with $S_A(l)$ the angular-momentum-resolved structure factor of the End Matter. Using the addition theorem for spherical harmonics, the real-space correlator follows as
\begin{equation}
\mathcal{C}_A(\gamma\pi) \propto
\sum_{l=0}^{2s}
(2l+1)\,S_A(l)\,P_l[\cos(\gamma\pi)],
\label{eq:correlator_expansion}
\end{equation}
where the overall normalization drops out of all ratios $Q_{\gamma,\gamma'}$.
The sum terminates at $l=2s=N_{\mathrm{orb}}-1$, since the projected
density operators $n_{lm}$ exist only for $l\le 2s$. At $\gamma=1/2$, all odd-$l$ contributions vanish, while the even-$l$ Legendre polynomials alternate in sign,
\begin{equation}
P_{2n}(0)=(-1)^n \frac{(2n)!}{2^{2n}(n!)^2}.
\end{equation}
Consequently, the correlator at this angle probes an alternating sum of even-angular-momentum contributions. In alternating sums, the high-$l$ coefficients $S_A(l)$, which encode short-distance correlations, can produce finite-size corrections. In Fig.~\ref{fig: figure s1}, we show that different choices of $Q_{\gamma,\gamma'}$ lead to the same conclusion as the main text, although some ratios oscillate more strongly. This confirms that the absence of a stable real fixed point for $\mathrm{Sp}(2)$ does not depend on the choice of $Q_{\gamma,\gamma'}$.

\begin{figure}
\centering\includegraphics[width=8.6cm]{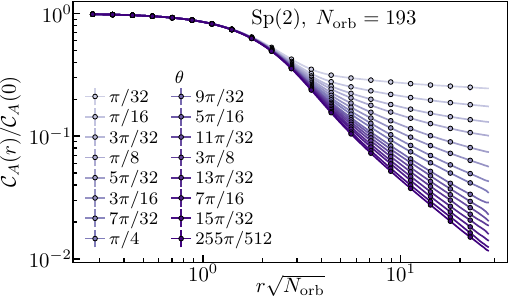}
\caption{\textit{Normalized two-point correlator 
for $\mathrm{Sp}(2)$.} All data are obtained from the same simulations used in Fig.~\ref{fig: figure 2} of the main text.}
	\label{fig: figure s2}
\end{figure}

In Fig.~\ref{fig: figure s2}, we study the (normalized) two-point correlator $\mathcal{C}_A(r)/\mathcal{C}_A(0)$ as a function of the chord distance $\left|\boldsymbol{r}_1-\boldsymbol{r_2} \right|$. At short distances, the curves are $\theta$-independent and the correlator does not capture long-distance physics. Beyond a kink, the curves separate and approach an asymptotic behavior that depends on the coupling. The correlation ratios $Q_{\gamma,\gamma'}$ must therefore be evaluated at sufficiently large separations. 

\end{document}